# Photorefractively Enabled Bidirectional Brillouin Lasing in an Ultracompact Lithium Niobate Microresonator

Chuntao Li[1,2,10], Jiale Deng[3,10], Yingnuo Qiu[2], Xiaochao Luo[2], Renhong Gao[4], Wenjie Wan[5], Huakang Yu[3,6,§], Jintian Lin[2,*], and Ya Cheng[1,4,7,8,9,†]

[1]*State Key Laboratory of Precision Spectroscopy, East China Normal University, Shanghai 200062, China*

[2]*State Key Laboratory of Ultra-intense Laser Science and Technology, Shanghai Institute of Optics and Fine Mechanics, Chinese Academy of Sciences, Shanghai 201800, China*

[3]*School of Physics and Optoelectronics, South China University of Technology, Guangzhou 510460, China*

[4]*The Extreme Optoelectromechanics Laboratory (XXL), School of Physics, East China Normal University, Shanghai 200241, China*

[5]*State Key Lab of Photonics and Communications, Shanghai Jiao Tong University Global College, Shanghai Jiao Tong University, Shanghai 200240, China*

[6]*Hangzhou International Innovation Institute, Beihang University, Hangzhou 311115, China*

[7]*Hefei National Laboratory, Hefei 230088, China*

[8]*Collaborative Innovation Center of Extreme Optics, Shanxi University, Taiyuan 030006, China*

[9]*Collaborative Innovation Center of Light Manipulations and Applications, Shandong Normal University, Jinan 250358, China*

[10]*Chuntao Li and Jiale Deng contributed equally to this work.*

[§]hkyu@scut.edu.cn

*jintianlin@siom.ac.cn

[†]ya.cheng@siom.ac.cn

# Abstract

Narrow-linewidth Brillouin microlasers which originate from the coherent interaction of photons with acoustic phonons, have offered high spectral purity both in optical and microwave regimes which is essential to a broad range of technologies and scientific disciplines including precision metrology, quantum technology, microwave photonics, and coherent information processing. Despite these breakthroughs, these generated low phase-noise sources generally suffer from unidirectional propagation and monochromatic output. Here we employ the giant photorefractive effect, anisotropic photoelastic tensors, and high quadratic nonlinearity associated with thin-film lithium niobate (TFLN) to enhance the Brillouin-microlaser. By harnessing the photorefractive effect, self-organized sub-wavelength photorefractive optical gratings are formed and enhanced in the Z-cut microresonators with sidewalls of relatively flat gradient, leading to the formation of strong mode splitting. This produces appreciable backward-reflection of the pump light and provides an additional degree of freedom to facilitate post-fabrication dispersion management. Consequently, under unidirectional continuous-wave excitation in the telecom band, counterpropagating pump field is built up, thereby yielding compact bi-directional, narrow-linewidth Brillouin microlaser with the smallest resonator diameter of only 24.92 μm, and enabling the first demonstration of a bi-directional frequency-doubled bi-chromatic output within a 116-μm-diameter microresonator.

Coherent opto-mechanical interactions (COMIs) in high-Q optical microresonators are coherent processes of travelling photons and acoustic phonons [1-4], enabling a wide range of advanced functionalities including low-noise radio-frequency oscillators, narrowband microwave photonic filters, narrow-linewidth lasers, tunable delay lines, and integrated laser gyroscopes. In recent years, there has been growing interest in manipulating the COMIs, including on-chip stimulated Brillouin lasing (SBL) [2-10] and thermally stable Brillouin-Kerr microcombs [11,12], to simultaneously enhance the performance of COMI based devices and facilitate the simplification of the device systems.

Specifically, on-chip SBL features narrow megahertz–scale optical gain bandwidth, distinct microwave–compatible frequency shifts from megahertz to gigahertz, and extremely narrow linewidth multiple resonances. These attributes enable narrow–linewidth Brillouin lasers but simultaneously complicate the alignment of the participating optical waves with high-Q cavity modes [2-9]. Owing to the fundamental constraint of phase-matching condition, SBL has been predominantly realized in millimeter-to-centimeter-scale resonators [5-7], with spectral coverage largely confined to telecom band. Integrating SBS into compact microresonators with diameters below 30 μm, thereby substantially enhancing opto-acoustic interactions and enabling device miniaturization, has remained elusive, primarily due to the significantly sparser mode density and the difficulty in maintaining high Q factors in such small cavities. This miniaturization simultaneously demands highly photoelastic platforms, low-loss micro/nano-fabrication processes, and reconfigurable post-fabrication dispersion trimming to compensate fabrication-induced imperfections.

Furthermore, conventional SBL typically operates in either the forward or backward direction, depending on whether low-frequency (MHz) or high-frequency (GHz) acoustic phonons are involved [3]. Such unidirectionality inherently restricts applications that rely on bidirectional propagating narrow-linewidth SBL signals, as required, for instance, in Brillouin laser gyroscopes [13,14]. In parallel, extending SBL to the visible-light spectral range [15-17], essential for addressing multiple trapping, cooling, and state-preparation transitions of atoms and ions for precise metrology and quantum technology, remains challenging due to elevated scattering loss in optical microresonators at shorter wavelengths [15-20]. Consequently, the realization of Brillouin microlasers simultaneously combined with narrow-linewidth, bi-directional operation, and visible-light output, alongside further miniaturization of the Brillouin laser resonator, remains an outstanding challenge. Addressing this issue calls for new COMI platforms that synergistically combine high photoelastic tensors, strong second order nonlinearity, reconfigurable dispersion trimming, and low-loss fabrication capabilities.

In this work, we exploit the giant photorefractive effect, anisotropic photoelastic tensors, and strong quadratic nonlinearity inherent in thin-film lithium niobate (TFLN) to significantly enhance the performance of Brillouin microlasers. By deliberately exciting self-organized sub-wavelength photorefractive optical gratings within Z-cut TFLN microresonators, transverse-magnetic (TM) pump mode splitting is produced, which simultaneously enables intracavity backscattering of the pump light and reconfigurable post-fabrication dispersion tailoring, thereby facilitating phase-matched nonlinear interactions in compact microresonators. Under unidirectional continuous-wave (CW) pumping in the telecom band, we experimentally demonstrate counterpropagating Brillouin microlaser emission with the smallest resonator diameter of only 24.92 μm. Additionally, a counterpropagating Brillouin microlaser with approximately 240-Hz narrow-linewidths in a 116-μm-diameter microresonator is demonstrated, companied with a counterpropagating visible-light Brillouin-quadratic output with a 799-Hz narrow-linewidth. These advancements are poised to unlock an array of new functionalities for SBL, with promising implications for miniaturized Brillouin laser gyroscopes, quantum technology, quantum sensing, and precision metrology.

# Results

## Microresonator design and post-fabrication dispersion trimming by harnessing photorefractive effect

Lithium niobate is a typical photorefractive (PR) material. In the presence of light illumination, photocurrent is generated through photovoltaic effect. Photo-induced charges are then trapped in defects of crystal, building up a space-charge field opposite to the direction of the photocurrent. This space-charge field can modulate the refractive index of the TFLN material through the electro-optic (EO) effect [21-25]. Photorefractive effect provides an additional, reconfigurable mechanism for establishing PR-induced gratings.

The PR-induced gratings could enhance pump backscattering and thereafter build up a counterpropagating pump field. This field can drive backward SBS relative to its own propagation direction, generating Stokes light that propagates in the forward direction as the original pump. This process can therefore support counterpropagating SBL. To analyze the behavior of this counterpropagating SBL system, we employ time-domain coupled-mode theory (TCMT), with the governing equations given by:

$$
\begin{aligned}
\frac{da_1}{dt} &= i\Delta_p a_1 - \frac{\gamma_p}{2} a_1 - g_b (b_1^* b_1) a_1 + i\kappa_{g,p} a_2 + \sqrt{\gamma_{ex}} s_{in} \\
\frac{da_2}{dt} &= i\Delta_p a_2 - \frac{\gamma_p}{2} a_2 - g_b (b_2^* b_2) a_2 + i\kappa_{g,p} a_1 \\
\frac{db_1}{dt} &= i\Delta_s b_1 - \frac{\gamma_s}{2} b_1 + g_b b_1 (a_1^* a_1) + i\kappa_{g,s} b_2 \\
\frac{db_2}{dt} &= i\Delta_s b_2 - \frac{\gamma_s}{2} b_2 + g_b b_2 (a_2^* a_2) + i\kappa_{g,s} b_1
\end{aligned}
\tag{1}
$$

where $a_1, b_2$ are amplitudes of forward propagating pump mode and Stokes mode, and $a_2, b_1$ are amplitudes of backward propagating pump mode and Stokes mode. $\Delta_{p(s)}$ denotes the optical frequency detuning from the resonant mode. $\gamma_{ex}$ represents the coupling strength with which the cavity is coupled to the waveguide. $\gamma_{p(s)}$ is the total loss of pump (Stokes) photon in system. $\kappa_{g,p(s)}$ is the coupling between clockwise (CW) and counter-clockwise (CCW) pump (Stokes) modes. $g_b$ is Brillouin gain coefficient which is defined in Ref. [26]. As the pump power reaches the SBL threshold, assuming the resonance condition of SBL is satisfied $\Delta_s = 0$, according to linear algebra, the condition for the existence of nonzero steady-state solutions of $|b_i|$ is

$$
A = \begin{vmatrix} (-\frac{\gamma_s}{2} + g_b |a_1|^2) & i\kappa_{g,s} \\ i\kappa_{g,s} & (-\frac{\gamma_s}{2} + g_b |a_2|^2) \end{vmatrix} = 0 . \tag{2}
$$

The threshold power of SBL can be then calculated (see Supplementary Materials). For nonzero Stokes-mode coupling $\kappa_{g,s}$, it is found that the forward and backward stimulated Brillouin laser (FSBL and BSBL) share the same threshold power. Pump mode coupling $\kappa_{g,p}$ redistributes the intracavity pump power between the CW and CCW pump modes, whereas $\mu_s$ exchanges energy between the two directions, thereby modifying the net Brillouin gain required for lasing.

In addition, FSBL to BSBL power ratio $|b_2|^2/|b_1|^2$ can be obtained by:

$$\frac{|b_2|^2}{|b_1|^2} = \kappa_{g,s}^2 \frac{1}{(-\frac{\gamma_s}{2} + g_b |a_2|^2)^2}. \tag{3}$$

The factor $\kappa_{g,s}$ quantifies the contribution of intrinsic Rayleigh scattering from Stokes modes. The second factor $\frac{1}{(-\frac{\gamma_s}{2} + g_b |a_2|^2)^2}$ describes the influence of the pump induced self-organized photorefractive gratings (SPG) and enhances the strength of the photorefractive effect. Further detailed theoretical analysis of the system is provided in Supplementary Materials.

Experimentally, we fabricated Z-cut high-Q TFLN microdisks using the femtosecond laser photolithography-assisted chemo-mechanical etching (PLACE) technique [27]. The scanning-electron-microscope image of the fabricated microdisk is shown in the bottom inset of Fig. 1. The microdisk is supported by a small silicon dioxide pillar to suppress acoustic leakage into the substrate [28-31]. It has a diameter of approximately 24.92 μm, a thickness of 800 nm, and a sidewall wedge angle of approximately 19°. Numerical simulations confirm that this geometry could support a rich set of optical and mechanical modes [31], facilitating the satisfaction of the phase-matching required for SBL despite its significantly reduced footprint and subsequent second-harmonic generation (SHG) of the Brillouin laser emission.

The experimental configuration for generating the counterpropagating Brillouin microlasers from compact microdisks and characterizing their lasing performance is schematically illustrated in Fig. 1. Details of the experimental setup are provided in Supplementary Materials. A narrow-linewidth tunable external-cavity diode laser, polarized in the TM state, serves as the pump source. At low pump level, it excites the cavity modes to characterize the mode structure by scanning the wavelength across the resonances. At elevated pump powers, it triggers backward SBS within the microdisk by tuning the wavelength into resonance. Meanwhile, Rayleigh scattering caused by surface roughness in the microdisk reflects a small fraction of the intracavity pump light, generating a weak counterpropagating pump wave [32]. Interference between the forward– and backward–propagating (i.e., CW and CCW) pump waves produces a steady standing wave intensity pattern. As TFLN is a photorefractive material, this spatial intensity modulation induces a PR grating with a period approximately equal to half the guided wavelength of the pump [21-25]. The induced grating further enhances the reflection of the forward–propagating pump light into the backward–propagating mode so as to increase the contrast of the standing-wave intensity pattern, thereby strengthening the grating. Although the refractive–index modulation induced by the PR effect is weak, the high Q factor ($\sim 10^6$) of our fabricated TFLN microresonator enhances the intracavity pump power intensity, making the modulation experimentally observable and enabling the PR effect to serve as a potential mechanism for post-fabrication dispersion tailoring.

First, the steady–state mode structure and its evolution in the compact TFLN microresonator are characterized, as shown in Fig. 2(a). By scanning a tunable pump laser with TM polarization state across the cavity modes near 1559.86 nm, exhibiting high loaded quality (Q) factors of $0.98×10^6$ (the lowest curve in Fig. 2(a)). In the absence of the photorefractive effect, the wavelength separation between these two modes deviates from the typical Brillouin shift, thereby precluding phase-matched SBS.

When the wavelength of the pump laser was tuned into resonance with the $TM_0$ mode at 1559.86 nm, the evolution of the mode structure as a function of the pump power was monitored by scanning a probe laser (see Supplementary Materials for details), with the results plotted as the other curves in Fig. 2(a). At low pump powers (1.0–3.42 mW), the pump mode exhibits a slight redshift and thermal broadening due to the thermo-optic effect [33,34], without any observable mode splitting; the pump wavelength resides on the blue-detuned side of the pump mode, while the Stokes mode remains essentially stationary.

As the pump power increases to 3.42 mW, the SPGs are enhanced, with their strength scaling proportionally to the incremental pump power. This enhancement backscatters more pump light into the backward-propagating mode, thereby reinforcing the standing-wave interference. Strong evidence for the SPGs is the modal splitting, exhibiting the formation of two super-modes, which comes from coupling between the pump cavity modes and the SPGs [22-24]. To be noted, the small gain bandwidth of stimulated refractive grating would only contribute to the mode splitting of the pump cavity modes [22], leading to the formation of a pair of super-modes. With increasing pump power, the mode-splitting strength is enhanced, as indicated by the larger gap between the split super-modes. Meanwhile, the short-wave super-mode is blue shifted, which will serve as the pump mode for SBS, allowing post-fabrication dispersion management for the SBS process.

## Generation of counterpropagating SBL processes in a 24.92-μm-diameter compact microresonator

When the pump power further reaches, both forward- and backward-propagating SBL signals were detected under unidirectional pumping, with their optical spectra presented in Fig. 2(b). The red and black traces represent the forward- and backward-propagating optical SBL signals, respectively, confirming the simultaneous generation of counterpropagating SBL in the microdisk resonator. The two Stokes peaks both appear at 1559.93 nm, corresponding to a wavelength separation of approximately 0.07 nm from the pump wavelength.

The lasing threshold behavior was experimentally characterized by measuring the Brillouin output power as a function of the on-chip pump power. As shown in Fig. 2(c), both the FSBL (red line) and BSBL (black line) signals exhibit clear threshold behavior. Linear fits yield nearly identical lasing thresholds of approximately 9.0 mW in both propagation directions. Above threshold, the backward SBL signal exhibits a higher slope efficiency of approximately 20.1%, whereas the forward SBL shows a slope efficiency of approximately 7.9%. The nearly identical thresholds suggest that both lasing signals arise from the same intracavity Brillouin gain process, in good agreement with the theoretical predictions.

To verify the Brillouin frequency shift, the microwave beat-note signal generated by heterodyning the pump and Stokes waves was measured using a high-speed photodetector (PD) connected to an electrical spectrum analyzer (ESA). In both propagation directions, a narrow radio-frequency (RF) peak centered at 9.14 GHz was observed (Fig. 2(d)), indicating an identical Brillouin frequency shift for the two counterpropagating processes within the microresonator. This result agrees well with the expected GHz-scale Brillouin frequency shift in the TFLN microresonators [31]. The phase noise of the generated microwave signal was further evaluated, as shown in Fig. 2(e). The phase noise was almost flat over the $10^7$–$10^8$ Hz offset range, corresponding to a white phase-noise level as low as −126.0 dBc/Hz. And the corresponding intrinsic linewidth of this beat-note signal was approximately 80.1 Hz, as shown in Fig. 2(f). Because the measured beat-note spectra in the two directions were nearly indistinguishable, only a representative spectrum obtained from the backward direction is shown in Figs. 2(d)–(f). These results indicate that the counterpropagating SBL signals maintain high temporal coherence and spectral purity.

## Demonstration of counterpropagating Brillouin–quadratic lasing processes in a 116-μm-diameter microresonator

In addition to the telecom-band SBL process, counterpropagating SHG of the SBL signals—i.e., Brillouin–quadratic signals—was simultaneously observed in the visible spectral region, benefiting from the combination of post-fabrication dispersion tailoring induced by the SPGs and the large mode density in a 116-μm-diameter resonator. The optical micrograph of the microdisk is plotted in the inset of Fig. 3(d). Figure 3(a) presents the observed optical spectra of both the FSBL and BSBL signals at 1563.38 nm, under unidirectional pumping at 1563.30 nm. The lasing thresholds were determined to be approximately 7.5 mW in both directions, and the RF beat-note signal generated by mixing the pump and either SBL signals was centered at 10.19 GHz. The spectral purity of the counterpropagating SBL signals was evaluated through frequency noise measurements based on a correlated self-heterodyne method [35]. Figure 3(b) presents the measured frequency noise spectra for the FSBL and BSBL signals. Both directions exhibit low white-frequency-noise floors on the order of tens of $Hz^2/Hz$, corresponding to short-term integral linewidths of approximately 240.71 Hz and 238.39 Hz for FSBL and BSBL signals, respectively. The measured lasing behavior and RF beat-note microwave signal are provided in Supplementary Materials. The nearly identical lasing threshold and frequency noise performance in both directions suggest that both lasing signals arise from the same intracavity Brillouin gain process, with the assistance of SPGs.

Figure 3(c) presents the optical spectrum of the forward-propagating Brillouin–quadratic signal collected from the output port of the tapered fiber, revealing a narrow emission peak centered at 781.69 nm, corresponding to the second harmonic of the SBL signal. The inset of Fig. 3(c) shows visible-light speckles located at both edges of the microdisk, imaged with an optical microscope imaging system in the cross-sectional view, providing additional evidence for the generation of counterpropagating SHG signals.

All the modes participating in the Brillouin-quadratic lasing process possess high loaded Q factors, exceeding $10^6$ (see Supplementary Materials), providing the cavity built-up enhancement necessary for efficient nonlinear frequency conversion within the same device. The measurement of the intrinsic linewidth of the visible Brillouin-quadratic lasing signal was performed by heterodyning the signal with an ultra-narrow-linewidth reference fiber laser, achieving a low white–noise–floor of 254.45 $Hz^2/Hz$ (Fig. 3(d)). Details of the heterodyne frequency-noise measurement of the Brillouin-quadratic lasing signal is provided in Supplementary Materials. Consequently, the intrinsic linewidth of the Brillouin–quadratic laser was estimated to be approximately 799.38 Hz. These results confirm that the high spectral purity of the Brillouin laser is largely preserved following the frequency-doubling process.

## Discussion and Conclusion

It is worth noting that the self-organized SPGs in this work are formed in a reconfigurable manner by exciting the photorefractive effect, without introducing any additional scattering loss [22-25]. This overcomes the long-standing 40-μm device-diameter limit [9,10], significantly reducing the Brillouin microlaser footprint while maintaining high optical Q factors in the compact photorefractive microdisk. Moreover, the grating period and strength of these SPGs were reconfigurable, depending on the pump wavelength and the pump power, yielding a highly controllable mode splitting for post-fabrication dispersion tailoring. Furthermore, these SPGs can be written and erased robustly for an unlimited number of cycles, just depending on the switching of the injected pump laser of only mW-pump-levels. As a result, by harnessing these SPGs, agile post-fabrication dispersion tailoring was performed, achieving significant enhancement of the Brillouin microlaser performance in terms of the simultaneous extension of propagation direction, operation wavelengths, footprint miniaturization, and the reinforcement of COMIs.

In summary, as a proof of concept, this work demonstrates—enabled by the formation of SPGS—a bidirectional Brillouin laser in the smallest microresonator and narrow-linewidth bidirectional bichromatic Brillouin lasing on the TFLN platform. Further combination of compact Brillouin microlasers with the photonic integration scalability enabled by tight optical confinement, low-loss propagation, a strong quadratic response, and high-speed electro-optic modulation on the TFLN platform [36-39] will significantly enhance device performance and facilitate practical applications in precision metrology, data processing, and quantum technology.

# Captions of figures:

FIG. 1 Schematic of the experimental setup for the generation of counterpropagating Brillouin microlasers in compact TFLN microdisks. EDFA, erbium doped fiber amplifier; PC, polarization controller; OC, optical circulator; CCD, charge-coupled device; OSA, optical spectrum analyser; PD, photodetector; ESA, electrical spectrum analyser; EOM, electro-optic modulator; VOA, variable optical attenuator. Inset (upper): schematic of the subwavelength photorefractive gratings formed in the microdisk under unidirectional laser pumping. Inset (bottom): Scanning-electron-microscope (SEM) image of the fabricated 24.92-μm-diameter TFLN microresonator.

FIG. 2 Generation of the counterpropagating Brillouin microlaser in the 24.92-μm-diameter microresonator. (a) Dynamic evolution of the pump mode with varying pump power, obtained by tuning the pump wavelength into mode resonance and scanning the probe wavelength. (b) Optical spectra of the generated forward- and backward-propagating SBL signals, depicted as a red line and a black line, respectively. (c) Output powers of the counterpropagating SBL signals as a function of the on–chip pump power. (d) Measurement of the RF beat-note spectrum obtained by heterodyning the pump and SBL signals. (e) Phase noise and (f) frequency noise spectra of the beat-note signal.

FIG. 3 Generation of the counterpropagating Brillouin-quadratic microlasers in single microresonators. (a) Optical spectra of the generated counterpropagating SBL signals. (b) Frequency noise spectra of the counterpropagating SBL signals. (c) Optical spectrum of the generated forward-propagating Brillouin-quadratic signal. Inset: Optical micrograph of the visible light emission from both edges of the cross-section of the microdisk. (d) Frequency noise spectrum of the beat-note signal generated by heterodyning the Brillouin-quadratic lasing signal with a narrow-linewidth reference laser, showing a low white frequency noise level of 254.45 $Hz^2/Hz$. Inset: Optical micrograph of the microdisk.

# Fig. 1

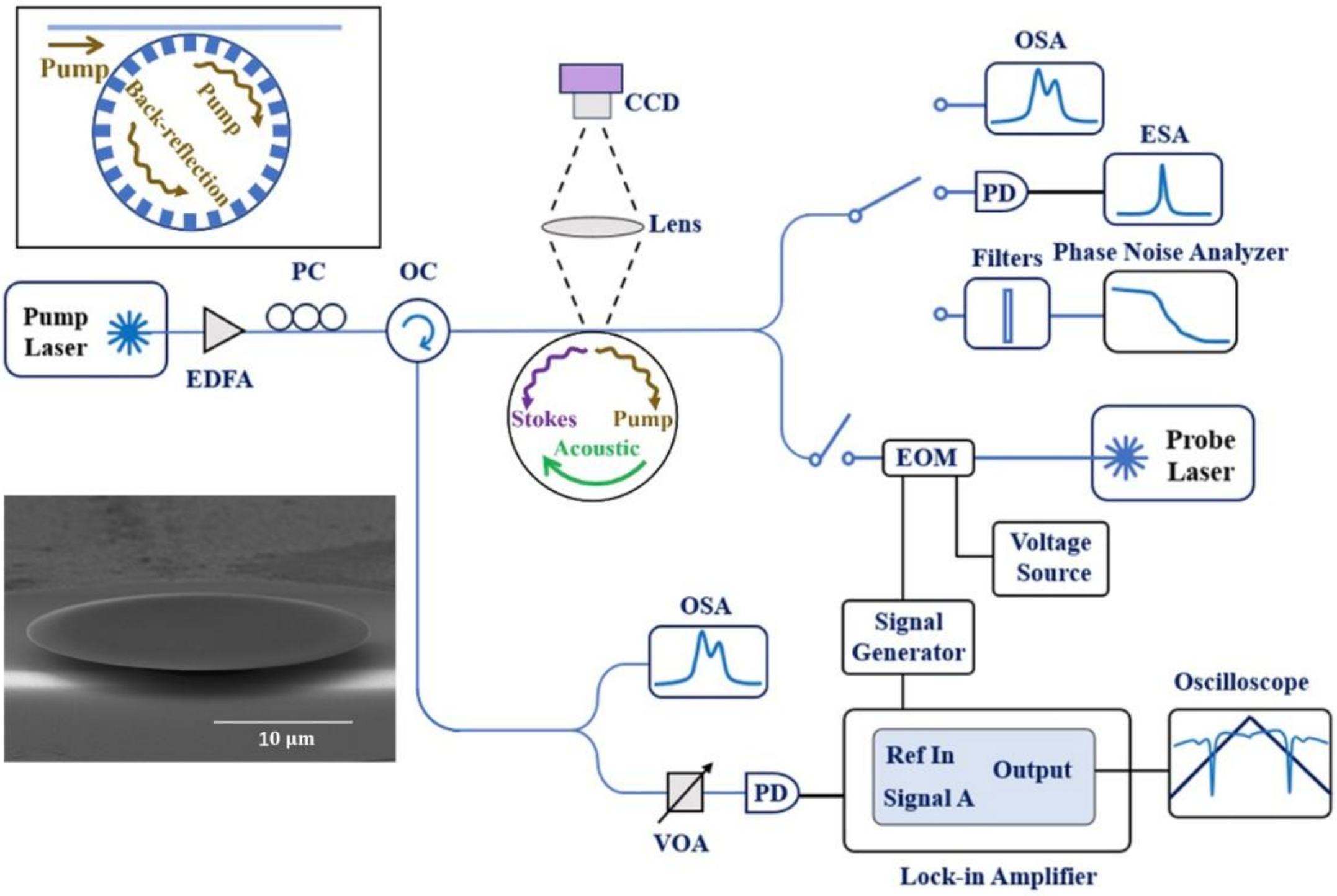

Pump
Pump
Back-reflection
Pump Laser
EDFA
PC
OC
CCD
Lens
Stokes
Pump
Acoustic
OSA
PD
ESA
Filters
Phase Noise Analyzer
EOM
Probe Laser
Voltage Source
Signal Generator
OSA
VOA
PD
Ref In
Signal A
Output
Lock-in Amplifier
Oscilloscope
10 μm

# Fig. 2

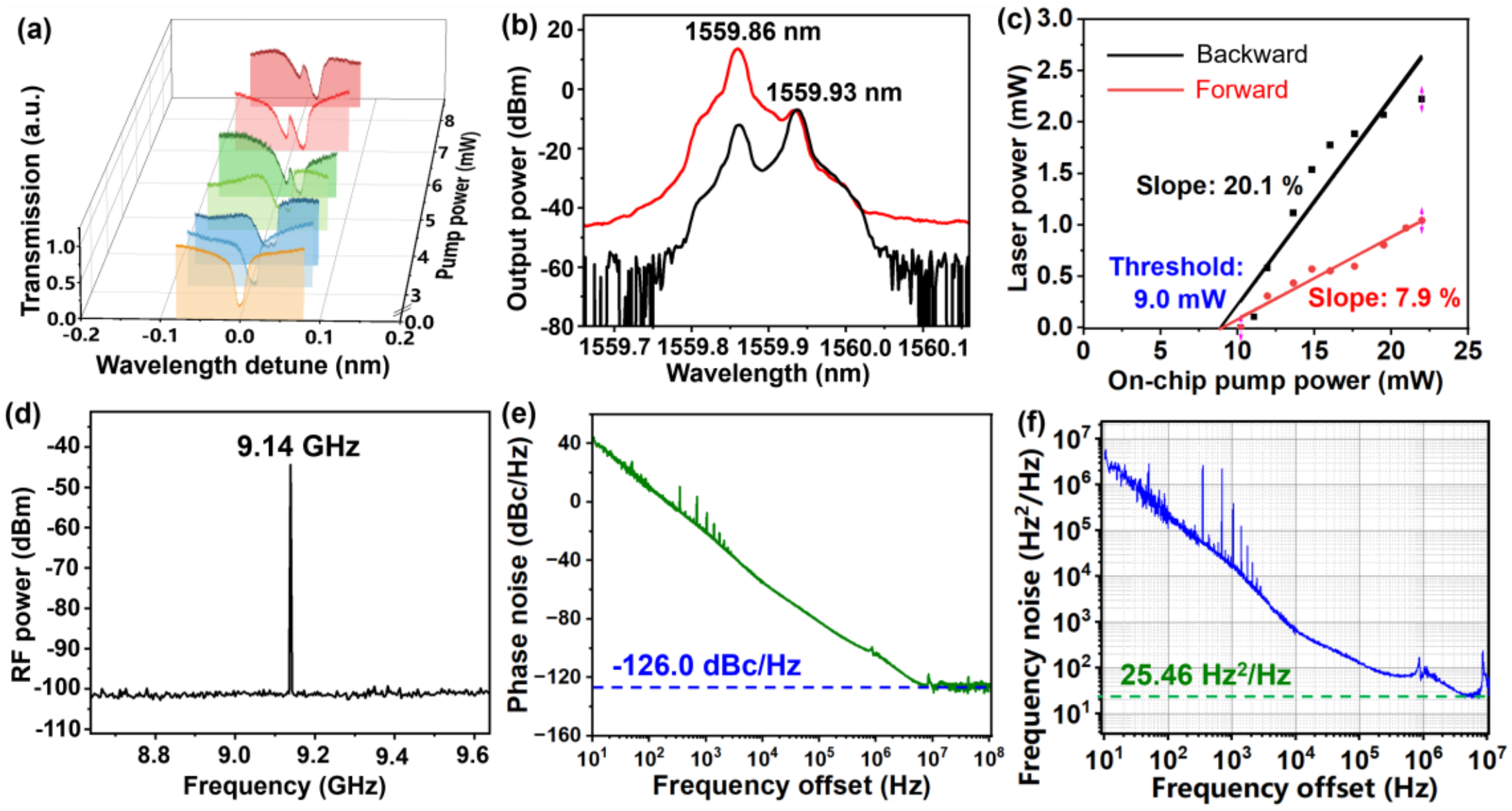

(a)
Transmission (a.u.)
0.0 0.5 1.0
Wavelength detune (nm)
-0.2 -0.1 0.0 0.1 0.2
Pump power (mW)
0.0 3 4 5 6 7 8
(b)
Output power (dBm)
20 0 -20 -40 -60 -80
1559.86 nm
1559.93 nm
1559.7 1559.8 1559.9 1560.0 1560.1
Wavelength (nm)
(c)
Laser power (mW)
3.0 2.5 2.0 1.5 1.0 0.5 0.0
Backward
Forward
Slope: 20.1 %
Threshold: 9.0 mW
Slope: 7.9 %
0 5 10 15 20 25
On-chip pump power (mW)
(d)
RF power (dBm)
-40 -50 -60 -70 -80 -90 -100 -110
9.14 GHz
8.8 9.0 9.2 9.4 9.6
Frequency (GHz)
(e)
Phase noise (dBc/Hz)
40 0 −40 −80 −120 −160
-126.0 dBc/Hz
$10^1$ $10^2$ $10^3$ $10^4$ $10^5$ $10^6$ $10^7$ $10^8$
Frequency offset (Hz)
(f)
Frequency noise ($Hz^2$/Hz)
$10^7$ $10^6$ $10^5$ $10^4$ $10^3$ $10^2$ $10^1$
25.46 $Hz^2$/Hz
$10^1$ $10^2$ $10^3$ $10^4$ $10^5$ $10^6$ $10^7$
Frequency offset (Hz)

**Fig. 3**

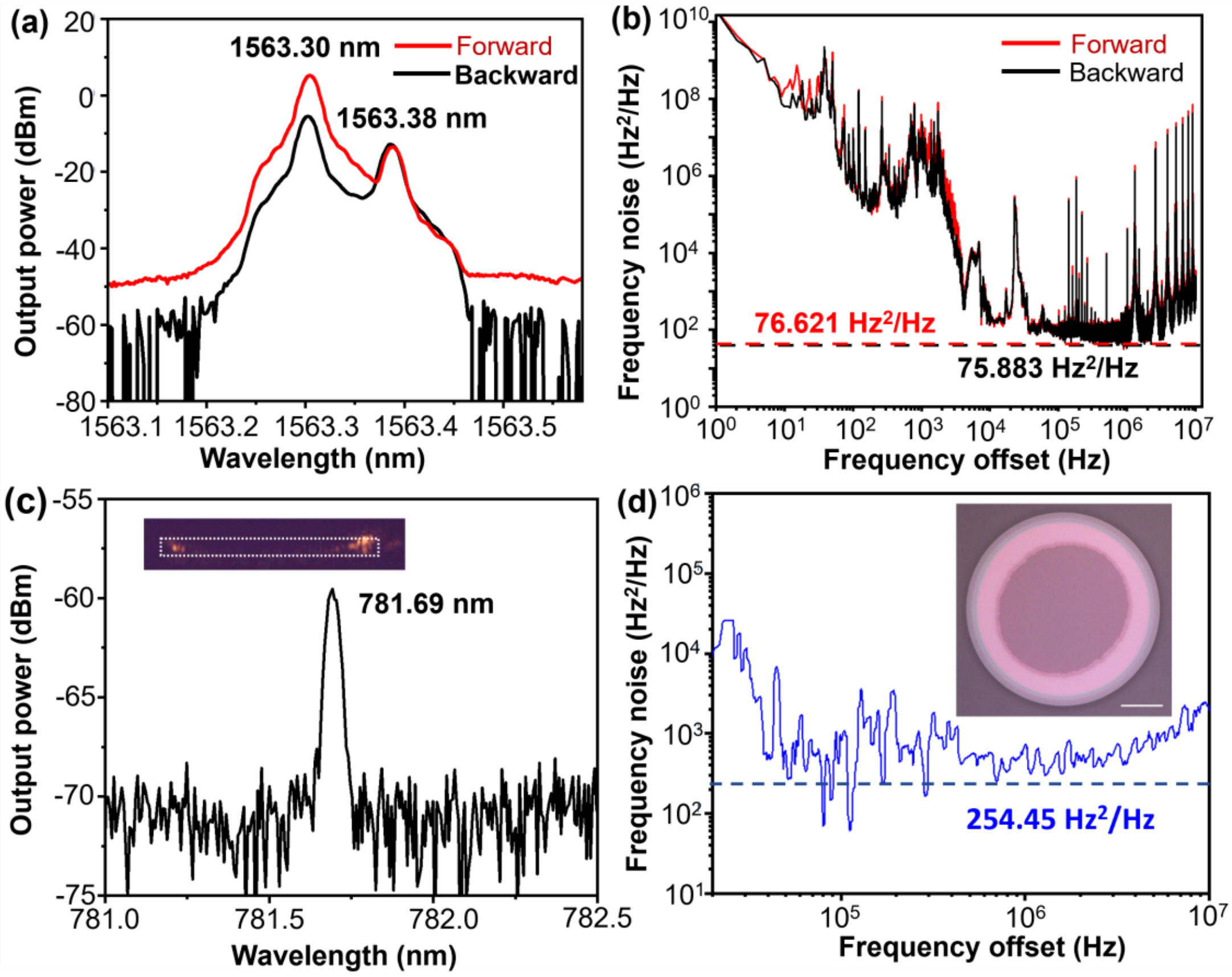

(a)
Output power (dBm)
20
0
-20
-40
-60
-80
1563.30 nm
1563.38 nm
Forward
Backward
1563.1 1563.2 1563.3 1563.4 1563.5
Wavelength (nm)
(b)
Frequency noise ($Hz^2$/Hz)
$10^{10}$
$10^8$
$10^6$
$10^4$
$10^2$
$10^0$
Forward
Backward
76.621 $Hz^2$/Hz
75.883 $Hz^2$/Hz
$10^0$ $10^1$ $10^2$ $10^3$ $10^4$ $10^5$ $10^6$ $10^7$
Frequency offset (Hz)
(c)
Output power (dBm)
-55
-60
-65
-70
-75
781.69 nm
781.0 781.5 782.0 782.5
Wavelength (nm)
(d)
Frequency noise ($Hz^2$/Hz)
$10^6$
$10^5$
$10^4$
$10^3$
$10^2$
$10^1$
254.45 $Hz^2$/Hz
$10^5$ $10^6$ $10^7$
Frequency offset (Hz)